\documentclass[man,12pt,floatsintext,donotrepeattitle]{apa7}

\usepackage{amsmath}
\usepackage{fontspec,unicode-math}
\usepackage[american]{babel}
\usepackage{csquotes}
\usepackage{setspace}
\usepackage{graphicx}
\usepackage{booktabs,threeparttable,array,tabularx}
\usepackage{tikz}
\newcommand{\figfont}{\sffamily\fontsize{8.5}{10.5}\selectfont}
\usetikzlibrary{positioning,plotmarks,matrix,arrows.meta}
\DeclareMathSizes{8.5}{9.5}{7}{5.5}
\usepackage{xcolor}
\usepackage{enumitem}
\usepackage{url}
\usepackage[style=apa,backend=biber,sortcites=true]{biblatex}
\DeclareLanguageMapping{american}{american-apa}
\let\citep\parencite
\let\citet\textcite
\AtBeginDocument{\hypersetup{hidelinks}}

\title{Assumption-Free Bounds for Cronbach's Alpha Under Arbitrary Missingness}
\shorttitle{Assumption-Free Bounds for Alpha}
\authorsnames[1,1,2,1]{Feng Ji, Yunxin Chen, Mark H. C. Lai, Biying Zhou}
\authorsaffiliations{{Department of Applied Psychology and Human Development, University of Toronto},{Faculty of Education, University of Macau}}
\authornote{
\addORCIDlink{Feng Ji}{0000-0002-2051-5453}

\addORCIDlink{Mark H. C. Lai}{0000-0002-9196-7406}

This work was supported by the University of Macau, Start-up Research Grant (SRG2025-00070-FED).

The empirical illustration uses the public \texttt{bfi} data set distributed with the R package \texttt{psych}, which was collected in the Synthetic Aperture Personality Assessment project. The simulation code and the results for every replication will be posted in a public repository when the article is submitted. This study was not preregistered.

We have no known conflict of interest to disclose.

Correspondence concerning this article should be addressed to Feng Ji, Department of Applied Psychology and Human Development, University of Toronto, 252 Bloor Street West, Toronto, ON M5S 1V6, Canada. Email: f.ji@utoronto.ca
}

\abstract{Cronbach's alpha is often reported for scales in which some item responses are missing. When responses are missing, alpha cannot be computed from the observed data alone. Deletion, imputation, maximum likelihood, and multiple imputation each give a single estimate, and each does so by making assumptions about the responses that were not observed. We ask what can be said about alpha without such assumptions. Each missing response is assumed only to lie within the score range of its item, and we compute the smallest and largest values of alpha over all completions satisfying this restriction. The resulting interval is a Manski-type identified set and should not be read as a confidence interval. If its lower endpoint exceeds a threshold such as .80, alpha exceeds the threshold whatever the missing responses were; if it does not, the conclusion depends on additional missing-data assumptions. We derive the bounds, show that the two variance components of alpha are quadratic functions of the missing values, and compute the endpoints by multistart box-constrained optimization. In a simulation study, the lower bound exceeded .80 only when the reliability of the scale was well above .80 and few responses were missing. For the five neuroticism items of a public Big Five data set (2,800 respondents, 0.85\% of the responses missing), conventional methods gave alphas between .812 and .816, and our proposed bounds were estimated at .795 and .818. We recommend reporting the bounds alongside the conventional estimate. We provide a web app to compute these bounds.}


\begin{document}
\maketitle

\clearpage
\section*{Translational Abstract}

Researchers often report Cronbach's alpha to show that the items of a questionnaire scale are consistent enough for their scores to be added together. In most real data sets, some participants leave some items unanswered. Alpha then has to be computed after removing people or filling in their missing answers, and each way of doing so relies on an assumption about what the missing answers would have been. This article asks what the recorded answers tell us about alpha without any such assumption. We keep every recorded answer as it is, allow each unanswered item to take any value on its response scale, and compute the lowest and the highest alpha that could result. If even the lowest value is above a benchmark such as .80, the conclusion that alpha exceeds the benchmark does not depend on how the missing answers are handled. If the lowest value falls below the benchmark, the conclusion rests on the missing-data method that was chosen. In a public personality data set with fewer than 1\% of answers missing, standard methods gave alphas between .812 and .816, but the estimated lower bound was .795. We recommend reporting these bounds next to the usual estimate as a sensitivity analysis.

\clearpage

\section*{Assumption-Free Bounds for Cronbach's Alpha Under Arbitrary Missingness}

Psychological researchers routinely report reliability when they use multi-item scales. In many articles, a set of questionnaire or test items is averaged or summed, Cronbach's alpha is reported as evidence of internal consistency, and the resulting score is then used in substantive analyses. Alpha remains the most familiar coefficient for this purpose \citep{Cronbach1951}. It appears in scale development, personality assessment, clinical screening, educational measurement, organizational psychology, and many other areas of behavioral science, partly because it is easy to compute, easy to recognize, and built into nearly every statistical package.

In most data sets, some of the item responses are missing. Participants skip items, discontinue surveys, decline sensitive questions, misunderstand branching logic, or fail to respond because of fatigue and inattention. In longitudinal studies, attrition and intermittent nonresponse are routine. In planned missingness designs, missing responses may even be introduced intentionally to reduce burden \citep{GrahamPlanned2006}. In all of these cases, reliability reporting requires a decision about how the missing responses are handled.

The complete-data formula for alpha makes clear why this is difficult. Let \(S_1,\ldots,S_K\) denote \(K\) item scores, and let the composite score be
\begin{equation}
Y=\sum_{j=1}^{K}S_j .
\end{equation}
At the population level, Cronbach's alpha can be written as
\begin{equation}
\alpha=
\frac{K}{K-1}
\left(
1-\frac{\sum_{j=1}^{K}\operatorname{Var}(S_j)}
{\operatorname{Var}(Y)}
\right).
\label{eq:alpha-pop}
\end{equation}
The sample estimate replaces the population variances with sample variances. When every item response is observed, this plug-in calculation is straightforward. When responses are missing, however, the item variances, item covariances, and total-score variance are not fully determined by the observed data. Any point estimate of alpha must therefore be produced by an additional rule: delete incomplete cases, compute pairwise covariances, impute the missing entries, or fit a model that reconstructs the covariance matrix.

Existing approaches differ in how they fill this gap. Listwise deletion is simple but can discard substantial information and can be biased when complete cases differ from incomplete cases. Pairwise deletion uses more observed responses but may combine different subsets of participants for different covariance entries, sometimes producing unstable covariance matrices. Simple imputation methods, such as item-mean or person-mean imputation, are easy to implement but can distort variances and covariances. More principled approaches, including expectation--maximization, maximum likelihood, and multiple imputation, estimate or average over the missing portions of the covariance structure under an assumed model \citep{Dempster1977,LittleRubin2019}. \citet{Enders2003,Enders2004} showed that likelihood-based approaches can reduce bias and improve interval performance relative to deletion methods when model assumptions are approximately correct. Robust extensions have also been proposed for settings that combine missingness with outlying observations or nonnormality \citep{ZhangYuan2016}.

Each of these methods gives the value that alpha would have if its missing-data assumptions held, and those assumptions usually cannot be checked. The usual taxonomy of missing completely at random (MCAR), missing at random (MAR), and missing not at random (MNAR) was developed to clarify when missingness can be ignored for likelihood- or imputation-based inference \citep{Rubin1976}. It does not make the missingness mechanism observable. MCAR can sometimes be assessed in limited ways, but MAR and MNAR are not empirically distinguishable from the observed item responses alone without additional assumptions \citep{SchaferGraham2002,Graham2009}. A model-based alpha estimate may therefore appear precise while depending on assumptions that are difficult to verify. The bounds proposed here are intended as a reference point that rests on very few assumptions and against which the estimates from those methods can be read.

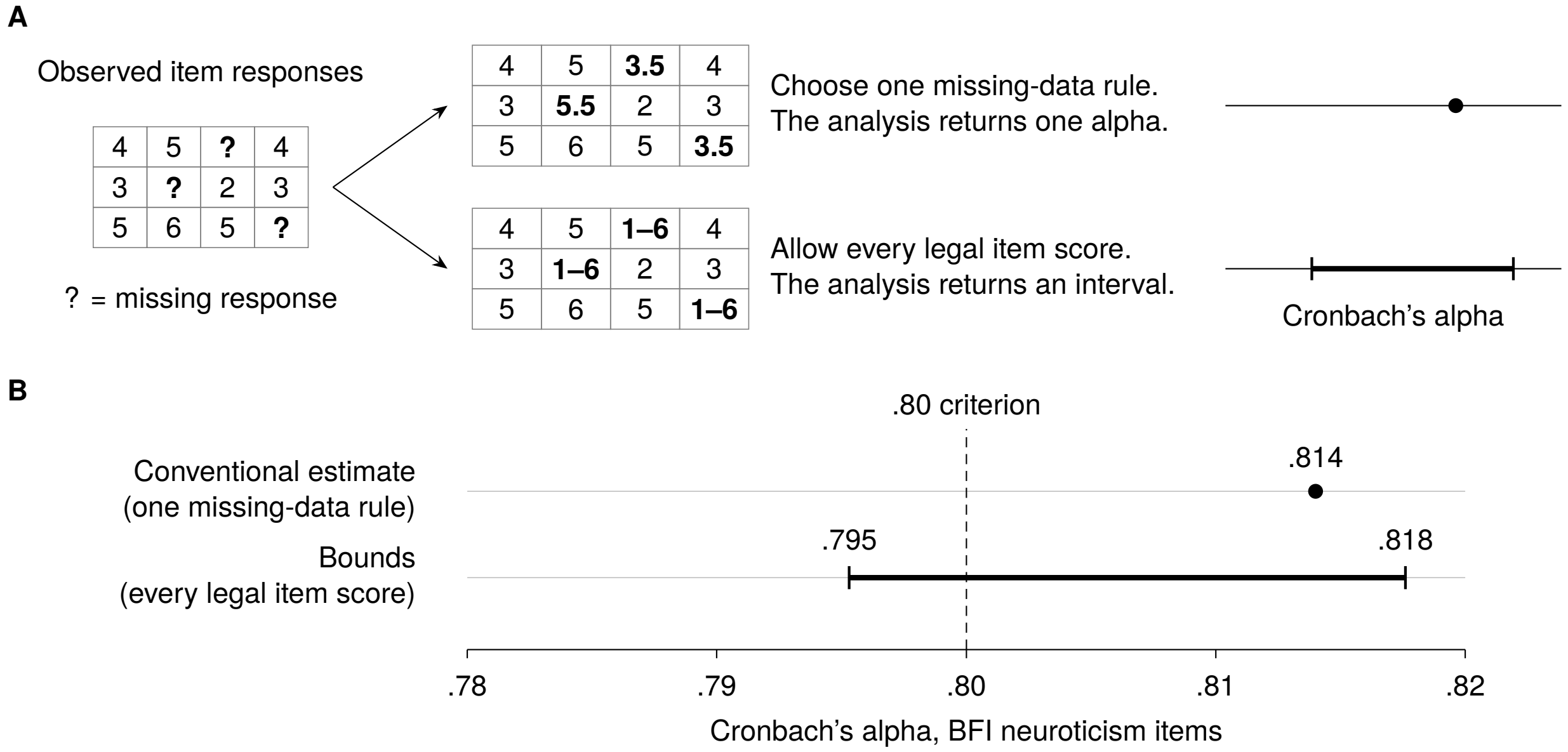
\begin{figure}[!htbp]
\caption{Intuition Behind the Proposed Bound}
\label{fig:intuition}
{\centering
\begin{tikzpicture}[font=\figfont, >={Stealth[length=4.5pt,width=3.6pt]}, line width=0.4pt]
\tikzset{resp/.style={matrix of nodes, ampersand replacement=\&, anchor=west,
  nodes={draw=black!50, line width=0.3pt, minimum width=#1, minimum height=0.42cm,
         inner sep=0pt, anchor=center},
  column sep=-0.3pt, row sep=-0.3pt}}
\node[anchor=north west, inner sep=0pt, font=\figfont\bfseries] at (0,0.15) {A};
\matrix (M) [resp=0.56cm] at (0.75,-1.75) {
  4 \& 5 \& \textbf{?} \& 4\\
  3 \& \textbf{?} \& 2 \& 3\\
  5 \& 6 \& 5 \& \textbf{?}\\};
\node[anchor=south] at ([yshift=3pt]M.north) {Observed item responses};
\node[anchor=north] at ([yshift=-3pt]M.south) {? = missing response};
\matrix (P) [resp=0.72cm] at (4.7,-0.90) {
  4 \& 5 \& \textbf{3.5} \& 4\\
  3 \& \textbf{5.5} \& 2 \& 3\\
  5 \& 6 \& 5 \& \textbf{3.5}\\};
\matrix (Q) [resp=0.72cm] at (4.7,-2.60) {
  4 \& 5 \& \textbf{1--6} \& 4\\
  3 \& \textbf{1--6} \& 2 \& 3\\
  5 \& 6 \& 5 \& \textbf{1--6}\\};
\draw[->] ([xshift=3pt]M.east) -- ([xshift=-3pt]P.west);
\draw[->] ([xshift=3pt]M.east) -- ([xshift=-3pt]Q.west);
\node[anchor=west, align=left, inner sep=0pt] at (7.95,-0.90)
  {Choose one missing-data rule.\\The analysis returns one alpha.};
\node[anchor=west, align=left, inner sep=0pt] at (7.95,-2.60)
  {Allow every legal item score.\\The analysis returns an interval.};
\draw (12.7,-0.90) -- (16.2,-0.90);
\fill (15.1,-0.90) circle[radius=2.2pt];
\draw (12.7,-2.60) -- (16.2,-2.60);
\draw[line width=1.6pt] (13.6,-2.60) -- (15.7,-2.60);
\draw[line width=0.8pt] (13.6,-2.72) -- (13.6,-2.48) (15.7,-2.72) -- (15.7,-2.48);
\node[anchor=north] at (14.45,-2.82) {Cronbach's alpha};
\node[anchor=north west, inner sep=0pt, font=\figfont\bfseries] at (0,-3.75) {B};
\begin{scope}[shift={(4.8cm,-6.57cm)}, x=260cm, y=1cm]
\foreach \y in {0.75, 1.65} \draw[black!25, line width=0.3pt] (0,\y) -- (0.04,\y);
\draw (0,0) -- (0.04,0);
\foreach \t/\lab in {0/.78, 0.01/.79, 0.02/.80, 0.03/.81, 0.04/.82} {
  \draw (\t,0) -- (\t,-0.09);
  \node[anchor=north] at (\t,-0.12) {\lab};
}
\node[anchor=north] at (0.02,-0.58) {Cronbach's alpha, BFI neuroticism items};
\draw[densely dashed] (0.02,0) -- (0.02,2.3);
\node[anchor=south] at (0.02,2.3) {.80 criterion};
\node[anchor=east, align=right] at (-0.0015,1.65) {Conventional estimate\\(one missing-data rule)};
\fill (0.034,1.65) circle[radius=2.2pt];
\node[anchor=south] at (0.034,1.75) {.814};
\node[anchor=east, align=right] at (-0.0015,0.75) {Bounds\\(every legal item score)};
\draw[line width=1.6pt] (0.0153,0.75) -- (0.0376,0.75);
\draw[line width=0.8pt] (0.0153,0.63) -- (0.0153,0.87) (0.0376,0.63) -- (0.0376,0.87);
\node[anchor=south] at (0.0153,0.89) {.795};
\node[anchor=south] at (0.0376,0.89) {.818};
\end{scope}
\end{tikzpicture}\par}
\figurenote{Standard missing-data analyses first choose a rule or model and therefore return one alpha estimate. The proposed analysis keeps the missing entries unrestricted except for their legal item ranges and returns the full set of alpha values compatible with the observed response matrix. In Panel A, the missing responses are replaced by item means (upper matrix) and by the range of legal scores, 1 to 6 (lower matrix). In the empirical example of Panel B (the BFI neuroticism items analyzed below), the conventional estimate exceeds .80, but the lower end of the assumption-free interval is below .80; therefore, the .80 claim is consistent with the chosen rule but not supported by the incomplete data alone.}
\end{figure}

In this article, we ask what can be concluded about alpha from the observed incomplete data alone, and we approach the question through partial identification. Partial identification replaces the search for a single value under strong assumptions with the set of values compatible with the data and a weaker set of assumptions \citep{Manski2003,Tamer2010,Molinari2020}. In the present setting, the weak assumption is simply that each missing response lies within the known score range of its item. For a Likert item scored from 0 to \(M\), a missing response is allowed to take any admissible value between 0 and \(M\). We then compute the lowest and highest values of Cronbach's alpha over all such completions. These values are Manski-type bounds for alpha. Figure~\ref{fig:intuition} illustrates the difference: a conventional analysis chooses a missing-data rule and reports a single estimate of alpha, whereas the proposed analysis reports the range of alpha over every legal value of the missing responses.

Alpha in this article is the conventional coefficient, computed from the covariance matrix of the raw item scores used to form the sum. For ordered-category items, some authors prefer coefficients based on polychoric correlations, often called ordinal alpha \citep{Zumbo2007,Gadermann2012}. Such coefficients describe the continuous variables assumed to underlie the response categories, and they are a different quantity from the alpha of the scored responses. Conventional alpha remains the reliability coefficient most often reported in psychological research \citep{Dunn2014,McNeish2018}. Treating ordered categories as continuous in a measurement model is a separate issue \citep{Rhemtulla2012}. Here the continuous relaxation applies only to the missing responses in the numerical search. The approach developed here does not carry over directly to polychoric-based coefficients, which depend on estimated thresholds and latent correlations; we return to this extension in the Discussion.

In applied reporting, alpha often serves as more than a descriptive statistic. A methods section may report that a five-item scale had \(\alpha=.82\), state that internal consistency was good or satisfactory, and then use the summed or averaged score in regression models, group comparisons, mediation analyses, clinical screening summaries, or other downstream analyses. This style of reporting reflects a familiar practice in which alpha is interpreted against conventional benchmarks: values around .70 are often treated as minimally acceptable in exploratory settings, whereas values around .80 or higher are commonly read as stronger evidence of internal consistency. These benchmarks are usually attributed to \citet{Nunnally1978} or to textbook rules of thumb \citep[e.g.,][]{GeorgeMallery2003,DeVellis2017}, but they are conventions of reporting practice more than recommendations of the sources cited for them. \citet{Lance2006} traced the .70 criterion to its source and showed that \citet{Nunnally1978} regarded .70 as sufficient only in the early stages of research, considered .80 adequate for basic research, and set .90 as the minimum when important decisions about individuals depend on the scores \citep[see also][]{NunnallyBernstein1994}. \citet{ChoKim2015} likewise argued against applying any single cutoff mechanically. We use .80 here because researchers commonly report alpha against this threshold. The question we examine is whether the statement that alpha exceeds .80, as researchers commonly make it, is supported by the incomplete item responses.

The lower bound is the endpoint that matters for such a statement. If the lower bound is above .80, then every completion of the missing responses within the item score range gives alpha above .80, and the conclusion holds whatever the missing responses were. If the lower bound is below .80, the scale may still be reliable under MAR, under a particular imputation model, or under a substantive model of nonresponse, but the observed data alone do not support that conclusion. A lower bound below .80 therefore does not show that reliability is low. It shows that the reliability claim requires assumptions beyond the observed responses and the item score ranges.

While we study alpha because it is so widely reported, its limitations are well documented. Alpha is not a general definition of reliability. It is a function of the item covariance matrix and has a direct reliability interpretation only under assumptions about the measurement model, including tau-equivalence or related parallel-item conditions. Cronbach himself later emphasized that alpha covers only a limited part of the reliability problem and should be understood within a broader system of reliability analysis \citep{CronbachShavelson2004}. When items have heterogeneous loadings, correlated errors, multidimensional structure, or unequal error variances, alpha can misrepresent the reliability of a composite score \citep{RevelleZinbarg2009,Sijtsma2009}. These limitations have motivated alternatives such as omega, coefficient H, structural-equation-model reliability, composite reliability for congeneric measures, and the greatest lower bound \citep{Raykov1997,GreenYang2009,Dunn2014,Flora2020,McNeish2018,Malkewitz2023}. Several recent tutorials and reviews have therefore urged researchers to match the reliability coefficient to the measurement model rather than defaulting to alpha \citep{ChoKim2015,Viladrich2017}. Those alternatives are often preferable when the data support the assumed latent-variable model. Alpha nevertheless remains central in psychological practice: many applied literatures have accumulated norms around it, and many researchers use it as a familiar descriptive summary of internal consistency. Here we ask how much of a reliability statement based on alpha is supported by the observed data alone when some item responses are missing.

In this article, we (a) introduce a partial-identification framework for Cronbach's alpha under arbitrary missingness and give the lower bound a clear decision interpretation; (b) derive a computational strategy based on the quadratic structure of the sample variances, which avoids brute-force enumeration of all missing-value completions; (c) evaluate the method in simulations that vary true reliability, missingness proportion, missingness mechanism, sample size, scale length, and response categories; and (d) provide an empirical illustration using a public personality data set, comparing the proposed lower bound with common missing-data treatments. We then discuss implications for reliability reporting, limitations, and extensions.

\section{Background: Reliability, Missing Data, and Partial Identification}

The methodological literature on reliability has emphasized that alpha is only one coefficient among many. \citet{Cortina1993} reviewed the theory and applications of alpha and showed that its magnitude depends on both average inter-item correlation and scale length. \citet{CronbachShavelson2004} placed alpha within a broader family of reliability and generalizability procedures, emphasizing that the relevant coefficient depends on the intended source of measurement error. \citet{Raykov1997} developed composite reliability estimation for congeneric measures, and \citet{GreenYang2009} showed how structural equation modeling can be used to estimate reliability for summed item scores without relying on tau-equivalence. Later work has encouraged applied researchers to report omega or other model-based coefficients when the measurement model supports them \citep{Dunn2014,Flora2020,McNeish2018}. \citet{RevelleZinbarg2009} compared alpha with other reliability coefficients and argued that different coefficients summarize different psychometric properties. \citet{Sijtsma2009} warned against the overuse of alpha as a general measure of reliability, and \citet{ChoKim2015} argued that alpha remains widely known but often poorly understood. These critiques are important for interpretation, but they do not remove the practical fact that alpha continues to be reported and used as a threshold statistic in psychological research.

The missing-data literature provides tools for estimating covariance structures from incomplete data. The modern framework begins with the distinction between the missingness mechanism and the analysis model \citep{Rubin1976,LittleRubin2019}. Likelihood-based methods and multiple imputation can use all available information and often outperform deletion methods, especially when auxiliary information makes MAR more plausible \citep{SchaferGraham2002,Graham2009}. Practical missing-data guidance also emphasizes transparent reporting, sensitivity analysis, and careful justification of assumptions rather than mechanical use of a single default method \citep{Newman2014}. In reliability contexts, \citet{Enders2003} demonstrated that expectation--maximization can provide improved alpha estimates under item-level missingness. Other studies have compared deletion, imputation, and modern missing-data methods for reliability coefficients across different missingness patterns and scale conditions \citep{Beland2016,Bell2016,Cuesta2014,Huisman2000,Kacak2024}. No single method performed best across these comparisons. Deletion and simple imputation can perform poorly; likelihood-based and imputation-based approaches can perform well when their assumptions are plausible; and MNAR mechanisms remain challenging because the distribution of unobserved item responses is not learned from the observed responses alone.

The proposed method is complementary to that literature. It asks what is identified before MCAR, MAR, or MNAR assumptions are imposed. This is the perspective of partial identification. \citet{Manski2003} showed that when a parameter is not point identified under weak assumptions, researchers can still report sharp bounds: the smallest and largest parameter values compatible with the observed information. \citet{Tamer2010} and \citet{Molinari2020} emphasized that the value of such bounds lies in showing which conclusions follow from weak assumptions and which require stronger ones. Sharp bounds are not confidence intervals. They describe identification uncertainty rather than sampling uncertainty. Inference for partially identified parameters can layer confidence procedures on top of estimated bounds \citep{ImbensManski2004,Chernozhukov2007,Stoye2009}, but that is a second layer of uncertainty. In missing-data problems, the identification distinction is important because the observed data may leave many covariance structures possible even in very large samples. A bound for alpha therefore shows how much of a reliability conclusion is identified by the observed item matrix, which a point estimate does not show.

Worst-case bounds are sometimes viewed as too conservative, but conservatism can be useful when a statistic is used to justify downstream substantive analyses. Reliability claims often precede regressions, group comparisons, mediation models, or longitudinal analyses. If the reliability evidence depends heavily on unexamined missing-data assumptions, those later conclusions inherit the same dependence. A lower bound makes that dependence explicit.

\section{Formal Setup}

Let \(S\in\mathbb R^{N\times K}\) be the person-by-item response matrix. The row index \(i=1,\ldots,N\) denotes persons and the column index \(j=1,\ldots,K\) denotes items. Let \(\Omega\subseteq\{1,\ldots,N\}\times\{1,\ldots,K\}\) be the set of missing positions, and let \(C=|\Omega|\) be the total number of missing item responses. For each missing position, define a list-to-matrix map \(\Lambda=\{(i_p,j_p)\}_{p=1}^{C}\), where \(p\) indexes the missing entries. Each item \(j\) has a legal score range \([\ell_j,u_j]\), defined on the scale on which the item enters the composite, that is, after any reverse scoring. To keep the notation simple, we write the common range \([0,M]\), which applies when all items share one response format. This is a notational convenience and involves no rescaling: items with different formats keep their own ranges, and \([\ell_j,u_j]\) then takes the place of \([0,M]\) in every expression below. Items should not be rescaled to a common range such as \([0,1]\) for this purpose, because alpha is not invariant to rescaling items separately. Changing the scale of one item changes its variance and its covariances with the other items, and therefore changes the coefficient that is being bounded.

A completion vector \(x=(x_1,\ldots,x_C)^\top\) assigns a value to every missing entry. The feasible completion set is
\begin{equation}
\mathcal X=
\begin{cases}
\{0,1,\ldots,M\}^{C}, & \text{for discrete item scores},\\
[0,M]^{C}, & \text{for the continuous relaxation}.
\end{cases}
\label{eq:feasible}
\end{equation}
With item-specific ranges, the feasible set is \(\prod_{p=1}^{C}\{\ell_{j_p},\ell_{j_p}+1,\ldots,u_{j_p}\}\) for discrete item scores and \(\prod_{p=1}^{C}[\ell_{j_p},u_{j_p}]\) for the continuous relaxation. The completed response matrix is
\begin{equation}
\widetilde S_{ij}(x)=
\begin{cases}
S_{ij}, & (i,j)\notin\Omega,\\
x_p, & (i,j)=(i_p,j_p)\in\Omega .
\end{cases}
\end{equation}
The completed total score for person \(i\) is
\begin{equation}
Y_i(x)=\sum_{j=1}^{K}\widetilde S_{ij}(x).
\end{equation}
Let \(\bar S_{\cdot j}(x)=N^{-1}\sum_{i=1}^{N}\widetilde S_{ij}(x)\) and \(\bar Y(x)=N^{-1}\sum_{i=1}^{N}Y_i(x)\). Define
\begin{equation}
s_X^2(x)=
\sum_{j=1}^{K}
\frac{1}{N-1}\sum_{i=1}^{N}
\left\{\widetilde S_{ij}(x)-\bar S_{\cdot j}(x)\right\}^{2},
\end{equation}
\begin{equation}
s_Y^2(x)=
\frac{1}{N-1}\sum_{i=1}^{N}
\left\{Y_i(x)-\bar Y(x)\right\}^{2}.
\end{equation}
The completed-data sample alpha is
\begin{equation}
\alpha(x)=
\frac{K}{K-1}
\left(1-\frac{s_X^2(x)}{s_Y^2(x)}\right),
\qquad s_Y^2(x)>0.
\label{eq:alpha-sample}
\end{equation}

The sharp lower and upper bounds are
\begin{equation}
\alpha_{\min}=\min_{x\in\mathcal X}\alpha(x),
\qquad
\alpha_{\max}=\max_{x\in\mathcal X}\alpha(x).
\label{eq:bounds}
\end{equation}
Under the sole restriction that each missing response lies in its admissible score range, Equation~\ref{eq:bounds} gives the sharp lower and upper endpoints for Cronbach's alpha. The sharpness argument is as follows. For any \(x\in\mathcal X\), the completed matrix \(\widetilde S(x)\) exactly reproduces all observed responses and assigns every missing response a legal item score. Because the analyst has imposed no missingness model, no response distribution, and no restrictions on the unobserved values beyond the item bounds, that completion cannot be ruled out by the observed data. Therefore \(\alpha(x)\) is an admissible value of alpha. Conversely, any value obtained from a completion outside \(\mathcal X\) either changes an observed response or assigns an impossible score to a missing response, so it is not compatible with the stated assumptions. The smallest and largest compatible values are therefore exactly the extrema in Equation~\ref{eq:bounds}. For the continuous relaxation, compactness of \(\mathcal X\) and continuity of \(\alpha(x)\) ensure that these extrema are attained whenever \(s_Y^2(x)>0\). For the discrete ordinal problem, \(\mathcal X\) is finite, so the extrema are also attained; the reported interval is the sharp bounding interval whose endpoints cannot be tightened without additional assumptions.

For a threshold such as .80, the lower bound has a direct implication. If \(\alpha_{\min}\ge .80\), then every admissible completion satisfies \(\alpha(x)\ge .80\). If \(\alpha_{\min}<.80\), at least one admissible completion falls below the threshold, so the observed incomplete data alone do not establish .80 reliability. This second case should not be described as evidence that the scale is unreliable. It means that the reliability claim depends on additional assumptions. These statements are conditional on the observed incomplete sample. A population-level statement would require an additional inferential layer, such as a one-sided confidence bound for the population lower endpoint \(\alpha_{\min}(P)\); this article keeps the primary focus on the identification statement because that component is usually obscured by conventional missing-data handling.

\section{Quadratic Representation and QP-Bisection}

Direct enumeration of \(\mathcal X\) is infeasible except for very small \(C\). If the items have \(M+1\) possible scores, exact enumeration requires \((M+1)^C\) evaluations. The key computational observation is that the two variance components in alpha are quadratic functions of \(x\). This is what makes quadratic programming (QP), the optimization of a quadratic function subject to linear constraints, the natural tool for the problem. Once a candidate value of alpha is fixed, the question of whether some completion reaches that value becomes a quadratic problem in which the only constraints are the score ranges. The approach therefore uses the algebraic form of alpha directly, whereas enumeration and random search over completions treat alpha as a black box and scale poorly with the number of missing responses. Let \(H=I_N-N^{-1}\mathbf 1\mathbf 1^\top\) be the centering matrix. Let \(Z_0\) be the \(N\times K\) matrix containing the observed item responses and zeros in the missing positions. For missing entry \(p\), define \(B_p=e_{i_p}e_{j_p}^{\top}\), where \(e_i\) denotes the \(N\)-dimensional vector with a 1 in position \(i\) and zeros elsewhere and \(e_j\) denotes the corresponding \(K\)-dimensional vector, so that \(B_p\) is the \(N\times K\) matrix with a single 1 in the position of the \(p\)th missing response. Then
\begin{equation}
\widetilde S(x)=Z_0+\sum_{p=1}^{C}x_pB_p .
\label{eq:linear}
\end{equation}
The score ranges do not appear in this representation. They enter only as the constraints on \(x\), so the expressions that follow hold for a common range and for item-specific ranges alike. The sum of item variances is
\begin{equation}
s_X^2(x)=
\frac{1}{N-1}\operatorname{tr}\left\{\widetilde S(x)^\top H\widetilde S(x)\right\},
\end{equation}
and the total-score variance is
\begin{equation}
s_Y^2(x)=
\frac{1}{N-1}\mathbf 1_K^\top
\widetilde S(x)^\top H\widetilde S(x)\mathbf 1_K .
\end{equation}
Expanding gives
\begin{equation}
s_X^2(x)=\frac{1}{2}x^\top A_Xx+b_X^\top x+c_X,
\qquad
s_Y^2(x)=\frac{1}{2}x^\top A_Yx+b_Y^\top x+c_Y .
\end{equation}
The expansion follows from the identity
\begin{equation}
\begin{aligned}
\operatorname{tr}\{(Z_0+\sum_p x_pB_p)^\top H(Z_0+\sum_q x_qB_q)\}
&=\operatorname{tr}(Z_0^\top HZ_0)\\
&\quad +2\sum_p x_p\operatorname{tr}(B_p^\top HZ_0)\\
&\quad +\sum_{p,q}x_px_q\operatorname{tr}(B_p^\top HB_q).
\end{aligned}
\label{eq:trace-expand}
\end{equation}
Collecting the constant, linear, and quadratic terms gives one convenient set of coefficients:
\begin{align}
(A_X)_{pq}
&=\frac{2}{N-1}\operatorname{tr}(B_p^\top HB_q),&
(b_X)_p
&=\frac{2}{N-1}\operatorname{tr}(B_p^\top HZ_0),&
c_X
&=\frac{1}{N-1}\operatorname{tr}(Z_0^\top HZ_0),\\
(A_Y)_{pq}
&=\frac{2}{N-1}\mathbf 1_K^\top B_p^\top HB_q\mathbf 1_K,&
(b_Y)_p
&=\frac{2}{N-1}\mathbf 1_K^\top B_p^\top HZ_0\mathbf 1_K,&
c_Y
&=\frac{1}{N-1}\mathbf 1_K^\top Z_0^\top HZ_0\mathbf 1_K.
\end{align}
These expressions also clarify why the missing-data problem is not solved by filling all missing values with the lowest or highest possible response. A missing value affects its own item variance through \(A_X\), affects the total-score variance through \(A_Y\), and interacts with other missing values differently depending on whether they occur in the same item or in the same respondent. For example, two missing responses in the same item jointly affect the centered item variance, whereas two missing responses from the same respondent jointly affect the total-score variance. The worst-case completion therefore need not be an all-low or all-high completion; it may involve a heterogeneous pattern of values across persons and items.

For bounded ordinal items, the sharp discrete bound is obtained by optimizing over \(\{0,\ldots,M\}^C\). The continuous relaxation optimizes over \([0,M]^C\). The continuous lower bound is weakly no larger than the discrete lower bound because it minimizes over a larger feasible set, and the continuous upper bound is weakly no smaller than the discrete upper bound. Thus, the continuous relaxation is conservative for threshold evaluation: if the continuous lower bound exceeds .80, then the discrete lower bound also exceeds .80. When the continuous lower bound fails to exceed .80, the discrete bound may still exceed .80, but additional integer optimization would be needed to establish that stronger claim.

For a target value \(a\), define
\begin{equation}
G_a(x)=K s_X^2(x)+\{a(K-1)-K\}s_Y^2(x).
\label{eq:Ga}
\end{equation}
The usefulness of \(G_a\) lies in its sign. To see this, start from the completed-data alpha in Equation~\ref{eq:alpha-sample}, compare it with the target value \(a\), and recall that multiplying both sides of an inequality by a positive quantity does not change its direction. Because \(s_Y^2(x)>0\),
\begin{align}
\alpha(x)\le a
&\Longleftrightarrow
\frac{K}{K-1}\left\{1-\frac{s_X^2(x)}{s_Y^2(x)}\right\}\le a\\
&\Longleftrightarrow
\frac{s_X^2(x)}{s_Y^2(x)}\ge 1-\frac{a(K-1)}{K}\\
&\Longleftrightarrow
K s_X^2(x)+\{a(K-1)-K\}s_Y^2(x)\ge 0 .
\end{align}
The first line substitutes the definition of \(\alpha(x)\) from Equation~\ref{eq:alpha-sample}. The second isolates the ratio of the two variance components. The third multiplies both sides by \(K s_Y^2(x)\) and collects terms, which gives the function \(G_a(x)\) defined in Equation~\ref{eq:Ga}. Thus \(\alpha(x)\le a\) is equivalent to \(G_a(x)\ge 0\), and the same algebra with the inequality reversed shows that \(\alpha(x)\ge a\) is equivalent to \(G_a(x)\le 0\). Moreover,
\begin{equation}
G_a(x)=\frac{1}{2}x^\top Q_ax+r_a^\top x+d_a,
\end{equation}
where
\begin{equation}
Q_a=K A_X+\{a(K-1)-K\}A_Y,
\end{equation}
\begin{equation}
r_a=K b_X+\{a(K-1)-K\}b_Y,\qquad
d_a=K c_X+\{a(K-1)-K\}c_Y .
\end{equation}

Thus, for any candidate value \(a\), there exists an admissible completion with \(\alpha(x)\le a\) if and only if \(\max_{x\in\mathcal X}G_a(x)\ge 0\). There exists an admissible completion with \(\alpha(x)\ge a\) if and only if \(\min_{x\in\mathcal X}G_a(x)\le 0\). This converts the original fractional optimization problem into a feasibility problem for a quadratic function over box constraints.

The bisection step uses this equivalence to keep \(\alpha_{\min}\) bracketed between two values that are moved toward each other. For the lower bound, the algorithm maintains an interval \([L,U]\) such that \(L<\alpha_{\min}\le U\). At midpoint \(m\), a feasible solution to \(\alpha(x)\le m\) proves that \(\alpha_{\min}\le m\), so the upper endpoint can be reduced to \(m\). If no feasible solution is found by the oracle, that is, by the routine that searches for a completion with \(G_m(x)\ge 0\), then all admissible completions have \(\alpha(x)>m\), so the lower endpoint can be increased to \(m\). With an exact feasibility oracle, after \(t\) iterations the interval width is \((U_0-L_0)/2^t\), so returning the midpoint when \(U-L\le 2\epsilon\) gives an \(\epsilon\)-accurate bound. In numerical work, the oracle is nonconvex and therefore approximate; for this reason, the implementation reports solver diagnostics and uses random starts and rough Monte Carlo bounds as checks on the bisection result. Figure~\ref{fig:algorithm} lists the steps of the procedure.

\begin{figure}[!htbp]
\caption{QP-Bisection Algorithm for the Lower Bound}
\label{fig:algorithm}
{\centering
\begin{minipage}{0.92\linewidth}
\begin{spacing}{1.05}
\small
\hrule height 0.8pt
\vspace{5pt}
\begin{enumerate}[leftmargin=0.85cm,itemsep=0.25em,topsep=0.2em]
\item Input an incomplete item matrix, item score bounds, tolerance \(\epsilon\), Monte Carlo sample size \(T\), and restart budget \(R\).
\item Index the missing locations and construct \(A_X,b_X,c_X,A_Y,b_Y,c_Y\).
\item Use anchor completions (all missing responses set to the lowest score, to the highest score, or to the midpoint of the score range) and \(T\) random completions to obtain rough diagnostic bounds.
\item Choose an interval \([L,U]\) containing \(\alpha_{\min}\).
\item Set \(m=(L+U)/2\).
\item Form \(G_m(x)\) and solve \(\max_{x\in\mathcal X}G_m(x)\) using \(R\) restarts.
\item If the best value is nonnegative, set \(U=m\); otherwise set \(L=m\).
\item Repeat Steps 5--7 until \(U-L\le 2\epsilon\).
\item Return \(\widehat\alpha_{\min}=(L+U)/2\), diagnostics, and any witness completion.
\end{enumerate}
\vspace{5pt}
\hrule height 0.8pt
\end{spacing}
\end{minipage}\par}
\figurenote{The upper bound is computed analogously by solving \(\min_{x\in\mathcal X}G_m(x)\) and reversing the bisection update.}
\end{figure}

The quadratic program is not necessarily convex, so the implementation uses multiple restarts and complementary optimization heuristics. Exact enumeration is used when \((M+1)^C\) is small. For larger problems, Monte Carlo sampling provides rough bounds, and QP-bisection provides refined feasible bounds. In applied work, the output should include the lower and upper bounds, the number of missing entries, the tolerance, the restart budget, solver status, and any witness completion associated with the bound.

We provide a web app at \url{https://alpha.feng-ji.org/}.

\section{Simulation Study}

\subsection{Design}

The simulation was designed to examine the .80 reporting threshold under controlled data-generating conditions. We asked under what conditions the incomplete item matrix, together with the legal item score ranges, implies that alpha exceeds .80. A worst-case lower bound is expected to be below the complete-data alpha. The central summary was therefore whether the condition-level mean lower bound exceeded .80.

\subsubsection{Data-Generating Model}

Complete item responses were generated from a single-factor measurement model. For person \(i=1,\ldots,N\) and item \(j=1,\ldots,K\),
\begin{equation}
Y_{ij}^{\ast}=\lambda \theta_i+\varepsilon_{ij},
\label{eq:sim-factor}
\end{equation}
where \(\theta_i\sim N(0,1)\) and \(\varepsilon_{ij}\sim N(0,\sigma_\varepsilon^2)\) independently across persons and items. Loadings were equal within a condition so that the data-generating model was deliberately simple and interpretable. For a scale with \(K\) parallel items and average inter-item correlation \(\rho\), alpha is
\begin{equation}
\alpha_{\mathrm{true}}=\frac{K\rho}{1+(K-1)\rho}.
\label{eq:alpha-true}
\end{equation}
Thus, for each target reliability we set
\begin{equation}
\rho=\frac{\alpha_{\mathrm{true}}}{K-\alpha_{\mathrm{true}}(K-1)},\qquad
\lambda=\sqrt{\rho},\qquad
\sigma_\varepsilon^2=1-\rho .
\end{equation}
This calibration gives each continuous item variance one and gives the complete continuous scale the desired reliability before discretization and missingness are introduced. The target reliabilities were \(\alpha_{\mathrm{true}}\in\{.80,.85,.90,.95\}\). The first value represents a data-generating reliability target at the reporting threshold; the higher values represent increasing reliability margins above the threshold. We chose targets at and above the threshold because the lower bound can exceed .80 only if the complete-data alpha lies some distance above .80, and the simulation was meant to show how large that distance has to be.

The continuous responses \(Y_{ij}^{\ast}\) were then converted to bounded ordinal item scores. For each item, empirical cut points were taken at the \(1/L,\ldots,(L-1)/L\) quantiles of the complete continuous responses, where \(L\in\{5,7\}\) is the number of response categories. Responses were scored \(0,\ldots,L-1\). This produced approximately balanced Likert-type categories while preserving the dependence structure generated by the factor model. The bound calculation used the known score range \([0,L-1]\) for every missing response. Discretization changes alpha. The target \(\alpha_{\mathrm{true}}\) in Equation~\ref{eq:alpha-true} describes the continuous responses, and the alpha of the scored categories is generally lower. We therefore distinguish two quantities in what follows. The target \(\alpha_{\mathrm{true}}\) only indexes the data-generating conditions. The complete-data alpha is Cronbach's alpha computed from the scored ordinal responses of a generated data set before any response is deleted, and it is the value against which the lower bound should be judged.

\subsubsection{Design Factors}

The ordinalization factor was restricted to \(L\in\{5,7\}\) in the expanded run. Formats with two to four categories were not included. Coarser formats lower the alpha of the scored responses further and deserve separate study; we return to them in the Limitations. The remaining factors were chosen to cover common psychological scale settings while keeping the number of simulated datasets large enough for stable condition-level summaries. Sample size was \(N\in\{100,300\}\), and scale length was \(K\in\{4,6,8\}\). These levels cover short applied scales and moderate multi-item scales without making the missing-value optimization dominated by very large missingness dimensions. Computation time is not a practical obstacle at these sizes or at considerably larger ones. In a Python implementation of the same multistart search (33 starts, one processor core), the lower bound took about 0.6 s for 300 respondents, eight items, and 120 missing responses; 1.3 s for 1,000 respondents, 20 items, and 200 missing responses; and 9 s for 10,000 respondents, 20 items, and 2,000 missing responses. In the largest of these problems, most runs reached the iteration limit before converging, so problems of that size call for a larger iteration budget or a stronger optimizer.

Missingness was imposed after discretization so that the bound operated on the same kind of bounded ordinal data encountered in applications. Let \(p_{\mathrm{miss}}\in\{.005,.01,.02,.03,.05\}\), and let \(C=\mathrm{round}(p_{\mathrm{miss}}NK)\) be the target number of missing item entries in a replication. For each mechanism, nonnegative cell weights \(w_{ij}\) were constructed and exactly \(C\) cells were sampled without replacement with probabilities proportional to \(w_{ij}\). This kept the overall missingness proportion fixed across mechanisms, so differences among mechanisms reflected the pattern of missingness rather than different amounts of missing information.

\subsubsection{Missing-Data Mechanisms}

Four missingness mechanisms were studied. Under MCAR, \(w_{ij}=1\) for all persons and items, so every item response had the same chance of being removed. Under covariate-based MAR, an observed binary covariate \(Z_i\sim\mathrm{Bernoulli}(.5)\) was generated independently of the item responses, and the weights were \(w_{ij}=2\) when \(Z_i=1\) and \(w_{ij}=1\) when \(Z_i=0\). This represents missingness related to an observed participant characteristic. Under correlation-based MAR, we first computed each item's realized average absolute correlation with the other items in the complete ordinal matrix,
\begin{equation}
\bar r_j=\frac{1}{K-1}\sum_{\ell\ne j}|r_{j\ell}|,
\end{equation}
and then set \(w_{ij}=\bar r_j/\bar r_{\cdot}\), where \(\bar r_{\cdot}=K^{-1}\sum_j \bar r_j\). More central or more highly related items were therefore more likely to be missing. This represents missingness related to observed item properties. Under tail-dependent MNAR, we computed each person's complete ordinal total score \(T_i=\sum_j S_{ij}\), defined \(d_i=|T_i-\mathrm{median}(T)|\), and set
\begin{equation}
w_{ij}=1+\frac{d_i}{N^{-1}\sum_{i'=1}^{N}d_{i'}} .
\end{equation}
Respondents at either tail of the latent trait distribution were therefore more likely to have missing item entries. This represents nonresponse related to the unobserved response values themselves.

\subsubsection{Computation and Summary Measure}

For each incomplete dataset, the proposed lower-bound calculation was applied to the observed ordinal matrix with the feasible completion set \([0,L-1]^C\). The simulation used the continuous box relaxation because it gives a conservative rule for ordinal data: if the continuous lower bound exceeds .80, then the exact discrete lower bound also exceeds .80. Each minimization used three deterministic starts, corresponding to all-low, all-high, and midpoint completions, plus 30 random integer starts. Each replication returned the complete-data alpha of the scored responses, the number of missing item entries, the optimized lower bound, and convergence diagnostics. The simulation summaries use the lower bound because the reporting question is one-sided: whether the data imply that alpha is at least .80.

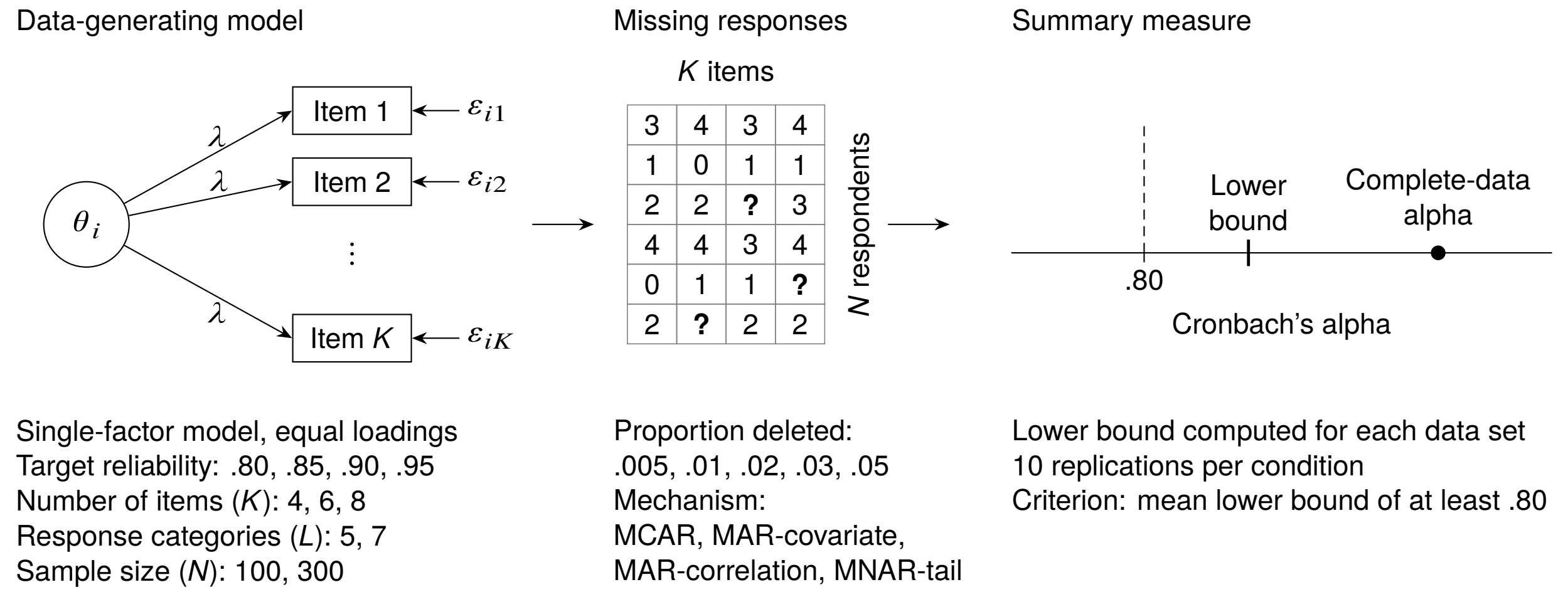
\begin{figure}[!htbp]
\caption{Simulation Design}
\label{fig:simdesign}
{\centering
\begin{tikzpicture}[font=\figfont, >={Stealth[length=4.5pt,width=3.6pt]}, line width=0.4pt]
\node[anchor=base west, inner sep=0pt] at (0,0) {Data-generating model};
\node[anchor=base west, inner sep=0pt] at (6.3,0) {Missing responses};
\node[anchor=base west, inner sep=0pt] at (10.5,0) {Summary measure};
\node[draw, circle, minimum size=0.9cm, inner sep=0pt] (th) at (0.75,-2.05) {\(\theta_i\)};
\tikzset{item/.style={draw, minimum width=1.25cm, minimum height=0.5cm, inner sep=0pt}}
\node[item] (i1) at (3.55,-0.85) {Item 1};
\node[item] (i2) at (3.55,-1.60) {Item 2};
\node[item] (iK) at (3.55,-3.25) {Item \textit{K}};
\node at (3.55,-2.36) {\(\vdots\)};
\draw[->] (th) -- node[pos=0.55, above, inner sep=1.5pt] {\(\lambda\)} (i1.west);
\draw[->] (th) -- node[pos=0.55, above, inner sep=1.5pt] {\(\lambda\)} (i2.west);
\draw[->] (th) -- node[pos=0.55, below, inner sep=1.5pt] {\(\lambda\)} (iK.west);
\draw[<-] (i1.east) -- ++(0.5,0) node[anchor=west, inner sep=1.5pt] {\(\varepsilon_{\mkern-1.5mu i1}\)};
\draw[<-] (i2.east) -- ++(0.5,0) node[anchor=west, inner sep=1.5pt] {\(\varepsilon_{\mkern-1.5mu i2}\)};
\draw[<-] (iK.east) -- ++(0.5,0) node[anchor=west, inner sep=1.5pt] {\(\varepsilon_{\mkern-1.5mu iK}\)};
\draw[->] (5.45,-2.05) -- (6.1,-2.05);
\matrix (D) [matrix of nodes, ampersand replacement=\&, anchor=west,
  nodes={draw=black!50, line width=0.3pt, minimum width=0.52cm, minimum height=0.42cm,
         inner sep=0pt, anchor=center},
  column sep=-0.3pt, row sep=-0.3pt] at (6.3,-2.05) {
  3 \& 4 \& 3 \& 4\\
  1 \& 0 \& 1 \& 1\\
  2 \& 2 \& \textbf{?} \& 3\\
  4 \& 4 \& 3 \& 4\\
  0 \& 1 \& 1 \& \textbf{?}\\
  2 \& \textbf{?} \& 2 \& 2\\};
\node[anchor=south, inner sep=2.5pt] at (D.north) {\textit{K} items};
\node[rotate=90, anchor=north, inner sep=2.5pt] at (D.east) {\textit{N} respondents};
\draw[->] (9.2,-2.05) -- (9.85,-2.05);
\draw (10.5,-2.35) -- (16.2,-2.35);
\draw (11.9,-2.35) -- (11.9,-2.45);
\node[anchor=north, inner sep=2pt] at (11.9,-2.45) {.80};
\draw[densely dashed] (11.9,-2.35) -- (11.9,-1.0);
\draw[line width=0.9pt] (13.0,-2.49) -- (13.0,-2.21);
\node[anchor=south, align=center, inner sep=2.5pt] at (13.0,-2.21) {Lower\\bound};
\fill (15.0,-2.35) circle[radius=2.2pt];
\node[anchor=south, align=center, inner sep=2.5pt] at (15.0,-2.21) {Complete-data\\alpha};
\node[anchor=north, inner sep=2pt] at (13.35,-2.9) {Cronbach's alpha};
\node[anchor=north west, align=left, inner sep=0pt] at (0,-4.1)
  {Single-factor model, equal loadings\\
   Target reliability: .80, .85, .90, .95\\
   Number of items (\textit{K}): 4, 6, 8\\
   Response categories (\textit{L}): 5, 7\\
   Sample size (\textit{N}): 100, 300};
\node[anchor=north west, align=left, inner sep=0pt] at (6.3,-4.1)
  {Proportion deleted:\\
   .005, .01, .02, .03, .05\\
   Mechanism:\\
   MCAR, MAR-covariate,\\
   MAR-correlation, MNAR-tail};
\node[anchor=north west, align=left, inner sep=0pt] at (10.5,-4.1)
  {Lower bound computed for each data set\\
   10 replications per condition\\
   Criterion: mean lower bound of at least .80};
\end{tikzpicture}\par}
\figurenote{The expanded simulation varied reliability margin above the .80 threshold, missingness proportion, missingness mechanism, sample size, number of items, and response categories. Each generated incomplete dataset was evaluated by the proposed lower bound and summarized by whether the condition-level mean lower bound exceeded .80. Crossing the six factors gave 960 conditions, each replicated 10 times. In the path diagram, \(\theta_i\) is the latent trait of respondent \(i\), \(\lambda\) is the common loading, and \(\varepsilon_{ij}\) is the residual; each item is the continuous response of Equation~\ref{eq:sim-factor} scored into \(L\) ordered categories. Question marks stand for deleted responses. The positions of the two values on the alpha axis are illustrative.}
\end{figure}

The final crossed design contained four target reliabilities \((.80,.85,.90,.95)\), five missingness proportions \((.005,.01,.02,.03,.05)\), two sample sizes \((100,300)\), three item counts \((4,6,8)\), two response category levels \((5,7)\), and four missingness mechanisms. This produced \(4\times5\times2\times3\times2\times4=960\) design conditions. Each condition was replicated 10 times, for a total of \(9{,}600\) simulated datasets. For condition \(d\), the primary summary was
\begin{equation}
\bar{\alpha}_{\min,d}=\frac{1}{10}\sum_{r=1}^{10}\widehat{\alpha}_{\min,dr}.
\label{eq:mean-bound}
\end{equation}
Here \(\widehat{\alpha}_{\min,dr}\) is the lower bound returned by the algorithm described above for replication \(r\) of condition \(d\), that is, the smallest alpha found by the multistart search over the completions of that incomplete data set. Because the search is not guaranteed to reach the global minimum, \(\widehat{\alpha}_{\min,dr}\) can lie slightly above the true \(\alpha_{\min}\). A condition was classified as meeting the .80 lower-bound criterion when \(\bar{\alpha}_{\min,d}\ge .80\). This criterion deliberately summarizes design-level behavior rather than treating individual replications as hypothesis tests. Figure~\ref{fig:simdesign} summarizes the steps of the simulation and the levels of the design factors.

\subsection{Transparency and Openness}

We report how we determined the number of replications, all data exclusions, and all conditions and outcome measures of the simulation, and we follow the Journal Article Reporting Standards \citep{Appelbaum2018}. The number of replications, 10 per condition, was fixed before the simulation was run, and no simulated data set was excluded from the analysis. The simulation was programmed in R \citep{RCoreTeamNV} and used the base function \texttt{optim} for the box-constrained optimization. The empirical illustration reported below is a secondary analysis of public, de-identified data distributed with the R package \texttt{psych} \citep{RevellePsych2024}; multiple imputation was carried out with the package \texttt{mice} \citep{vanBuuren2011}. The simulation code, the result for every replication, and the code for the empirical illustration will be posted in a public repository when the article is submitted. The study was not preregistered. Generative AI tools \citep{OpenAICodex,AnthropicClaude} were used in checking the analysis code and in revising the text; the authors reviewed all code, results, and text and are responsible for the content of the article.

\subsection{Results}

Across the 960 expanded simulation conditions, 518 produced a mean lower bound at or above .80, corresponding to 54.0\% of the design conditions. This percentage is specific to the present design and does not indicate how often the criterion would be met in applied studies, because the simulation was intentionally focused on favorable reliability targets and relatively low missingness. As a calibration check, the complete-data alpha of the scored responses averaged .772, .826, .881, and .936 across the four target reliability levels \((.80,.85,.90,.95)\), respectively. The results differed sharply across the reliability targets. No condition with \(\alpha_{\mathrm{true}}=.80\) met the .80 lower-bound criterion, even when only 0.5\% of item responses were missing. This result should not be read as an effect of missing responses. At this target the complete-data alpha was already below .80 in 2,018 of the 2,400 data sets before any response was deleted, so the criterion could not be met however few responses were missing. The effect of missingness is seen in the data sets whose complete-data alpha was at least .80. There were 7,271 such data sets, and in 2,020 of them (27.8\%) the lower bound fell below .80 after deletion: 327 of 382 at the .80 target, 1,265 of 2,090 at the .85 target, 419 of 2,399 at the .90 target, and 9 of 2,400 at the .95 target.

\begin{figure}[!htbp]
\caption{Expanded Simulation Results for the .80 Lower-Bound Criterion}
\label{fig:heat80}
{\centering
\begin{tikzpicture}[font=\figfont]
\tikzset{
  s95/.style={mark=*, mark size=2pt},
  s90/.style={mark=*, mark size=2pt, mark options={fill=white}},
  s85/.style={mark=square*, mark size=1.8pt, mark options={fill=black}},
  s80/.style={mark=square*, mark size=1.8pt, mark options={fill=white}}}
\begin{scope}[x=118cm, y=0.1cm]
\node[anchor=south west, inner sep=0pt, font=\figfont\bfseries] at (-0.0105,51) {A};
\draw (0,-2.6) -- (0.0525,-2.6);
\draw (0,-2.6) -- (0,48);
\foreach \t/\lab in {0.005/.005, 0.01/.01, 0.02/.02, 0.03/.03, 0.05/.05} {
  \draw (\t,-2.6) -- (\t,-3.7);
  \node[anchor=north] at (\t,-4.0) {\lab};
}
\foreach \t in {0,12,24,36,48} {
  \draw (0,\t) -- (-0.0009,\t);
  \node[anchor=east] at (-0.0011,\t) {\t};
}
\node[anchor=north] at (0.02625,-9.0) {Proportion of item responses missing};
\node[rotate=90, anchor=south] at (-0.0066,24) {Conditions meeting the criterion};
\draw plot[s95] coordinates {(0.0041,48) (0.0091,48) (0.0191,48) (0.0291,48) (0.0491,48)};
\draw plot[s90] coordinates {(0.0059,48) (0.0109,48) (0.0209,48) (0.0309,47) (0.0509,7)};
\draw plot[s85] coordinates {(0.0041,45) (0.0091,32) (0.0191,3) (0.0291,0) (0.0491,0)};
\draw plot[s80] coordinates {(0.0059,0) (0.0109,0) (0.0209,0) (0.0309,0) (0.0509,0)};
\end{scope}
\begin{scope}[xshift=8.55cm, yshift=-8.2286cm, x=118cm, y=13.7143cm]
\node[anchor=south west, inner sep=0pt, font=\figfont\bfseries] at (-0.0105,0.9719) {B};
\draw (0,0.581) -- (0.0525,0.581);
\draw (0,0.581) -- (0,0.95);
\foreach \t/\lab in {0.005/.005, 0.01/.01, 0.02/.02, 0.03/.03, 0.05/.05} {
  \draw (\t,0.581) -- (\t,0.573);
  \node[anchor=north] at (\t,0.5708) {\lab};
}
\foreach \t/\lab in {0.60/.60, 0.70/.70, 0.80/.80, 0.90/.90} {
  \draw (0,\t) -- (-0.0009,\t);
  \node[anchor=east] at (-0.0011,\t) {\lab};
}
\node[anchor=north] at (0.02625,0.5344) {Proportion of item responses missing};
\node[rotate=90, anchor=south] at (-0.0066,0.775) {Mean lower bound};
\draw[black!45, line width=0.5pt] (0,0.80) -- (0.0525,0.80);
\draw plot[s95] coordinates {(0.005,0.9284) (0.01,0.9212) (0.02,0.9069) (0.03,0.8910) (0.05,0.8561)};
\draw plot[s90] coordinates {(0.005,0.8732) (0.01,0.8614) (0.02,0.8453) (0.03,0.8261) (0.05,0.7808)};
\draw plot[s85] coordinates {(0.005,0.8150) (0.01,0.8038) (0.02,0.7833) (0.03,0.7581) (0.05,0.7085)};
\draw plot[s80] coordinates {(0.005,0.7596) (0.01,0.7469) (0.02,0.7238) (0.03,0.6981) (0.05,0.6333)};
\end{scope}
\begin{scope}[shift={(3.15cm,-2.0cm)}]
\node[anchor=east] at (0.55,0) {Target reliability};
\draw (0.9,0) -- (1.8,0);
\draw plot[only marks, s95] coordinates {(1.35,0)};
\node[anchor=west] at (1.85,0) {.95};
\draw (3.2,0) -- (4.1,0);
\draw plot[only marks, s90] coordinates {(3.65,0)};
\node[anchor=west] at (4.15,0) {.90};
\draw (5.5,0) -- (6.4,0);
\draw plot[only marks, s85] coordinates {(5.95,0)};
\node[anchor=west] at (6.45,0) {.85};
\draw (7.8,0) -- (8.7,0);
\draw plot[only marks, s80] coordinates {(8.25,0)};
\node[anchor=west] at (8.75,0) {.80};
\end{scope}
\end{tikzpicture}\par}
\figurenote{Panel A reports the number of design conditions whose mean lower bound exceeded .80 within each target-reliability-by-missingness cell. Each cell contains 48 conditions from crossing sample size, item count, response categories, and missingness mechanism. Panel B reports the average lower bound in the same cells. The gray horizontal line in Panel B marks .80. In Panel A, the points of each series are shifted slightly to the left or right so that series with equal counts remain visible. The figure shows that reliability margin and missingness proportion determine whether the lower-bound criterion is met: the .80 reliability target does not support an assumption-free .80 conclusion after ordinalization, sampling variation, and worst-case completion are considered, whereas higher reliability targets can tolerate more missingness.}
\end{figure}
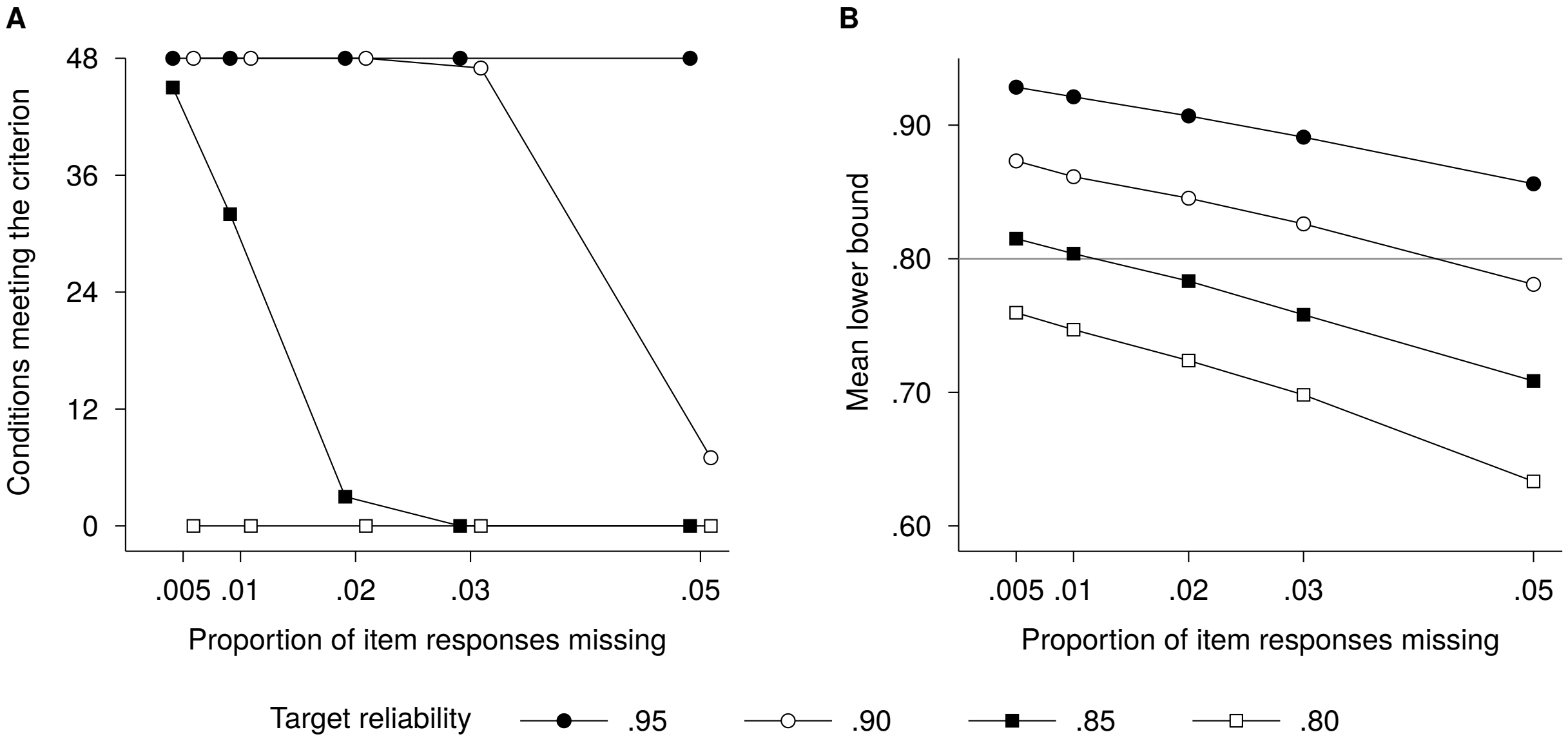

The .80 lower-bound criterion was more often met once the reliability target moved above the threshold, but the amount of reliability margin needed depended sharply on missingness. With \(\alpha_{\mathrm{true}}=.85\), the criterion was met frequently when \(p_{\mathrm{miss}}=.005\) or \(.01\), rarely at \(p_{\mathrm{miss}}=.02\), and never at \(p_{\mathrm{miss}}\ge .03\). With \(\alpha_{\mathrm{true}}=.90\), the criterion was met in nearly all conditions through \(p_{\mathrm{miss}}=.03\), but rarely at \(p_{\mathrm{miss}}=.05\). With \(\alpha_{\mathrm{true}}=.95\), all tested missingness levels met the .80 criterion. Figure~\ref{fig:heat80} displays the same boundary in two ways: Panel A gives the number of successful crossed conditions in each reliability-by-missingness cell, and Panel B gives the corresponding average lower bound.

\begin{table}[!htbp]
\caption{Conditions Meeting the .80 Lower-Bound Criterion by Design Feature and Target Reliability}
\label{tab:sim80}
\centering

\begin{threeparttable}
\begin{tabular*}{0.82\linewidth}{@{\extracolsep{\fill}}lrrrrr@{}}
\toprule
 & & \multicolumn{4}{c}{Target reliability}\\
\cmidrule{3-6}
Design feature and level & \multicolumn{1}{r}{\textit{n}} & .80 & .85 & .90 & .95\\
\midrule
Missing proportion\\
\hspace{1em}.005 & 48 & 0 & 45 & 48 & 48\\
\hspace{1em}.01 & 48 & 0 & 32 & 48 & 48\\
\hspace{1em}.02 & 48 & 0 & 3 & 48 & 48\\
\hspace{1em}.03 & 48 & 0 & 0 & 47 & 48\\
\hspace{1em}.05 & 48 & 0 & 0 & 7 & 48\\
\addlinespace[3pt]
Sample size\\
\hspace{1em}100 & 120 & 0 & 39 & 99 & 120\\
\hspace{1em}300 & 120 & 0 & 41 & 99 & 120\\
\addlinespace[3pt]
Number of items\\
\hspace{1em}4 & 80 & 0 & 22 & 63 & 80\\
\hspace{1em}6 & 80 & 0 & 29 & 65 & 80\\
\hspace{1em}8 & 80 & 0 & 29 & 70 & 80\\
\addlinespace[3pt]
Response categories\\
\hspace{1em}5 & 120 & 0 & 33 & 97 & 120\\
\hspace{1em}7 & 120 & 0 & 47 & 101 & 120\\
\addlinespace[3pt]
Mechanism\\
\hspace{1em}MCAR & 60 & 0 & 24 & 50 & 60\\
\hspace{1em}MAR-covariate & 60 & 0 & 19 & 50 & 60\\
\hspace{1em}MAR-correlation & 60 & 0 & 18 & 51 & 60\\
\hspace{1em}MNAR-tail & 60 & 0 & 19 & 47 & 60\\
\addlinespace[3pt]
All conditions & 240 & 0 & 80 & 198 & 240\\
\bottomrule
\end{tabular*}
\vspace{3pt}
\begin{tablenotes}[flushleft]\small
\item \textit{Note.} Entries are the numbers of design conditions whose mean lower bound was at least .80. \textit{n} = number of conditions at that level within each target reliability. In all, 518 of the 960 conditions met the criterion. Because the design was fully crossed, the counts are descriptive summaries rather than marginal causal effects of the factors.
\end{tablenotes}
\end{threeparttable}

\end{table}

Table~\ref{tab:sim80} gives the number of conditions meeting the criterion for each design feature separately within each target reliability, because the targets differ greatly in how often the criterion was met. Within a target, the secondary design factors mattered much less than the reliability-by-missingness boundary. Conditions meeting the .80 criterion were nearly balanced across \(N=100\) and \(N=300\) and across the four missingness mechanisms. Longer scales and seven-category responses produced more successful conditions, mainly at the .85 target (29 vs.\ 22 of 80 conditions for eight vs.\ four items, and 47 vs.\ 33 of 120 conditions for seven vs.\ five categories), but these differences were modest compared with the reliability and missingness gradients. This pattern is what the structure of the problem leads one to expect. The lower bound depends on how much of the covariance among the items is fixed by the observed responses, whatever values the missing responses take. When reliability is well above the threshold, more of that covariance has to be removed before alpha falls below .80, and each additional missing cell gives the worst-case completion more room to change the item variances and the total-score variance.

The simulation therefore supports a conservative reading of the bound. The bound does not recover the information that the missing responses would have carried; it shows how far a reliability claim depends on them. The claim that alpha is at least .80 could be made without missing-data assumptions when the complete-data alpha was well above .80 and few responses were missing. When the lower bound is below .80, the scale has not been shown to be unreliable, but the incomplete data alone do not establish that alpha reaches .80. This case arises in practice, because a conventional point estimate can be slightly above .80 while the lower bound is below it.
\section{Empirical Illustration: Big Five Neuroticism Items}

To show how the method behaves in a real psychological dataset, we analyzed the public \texttt{bfi} data from the \texttt{psych} package \citep{RevellePsych2024}. The dataset contains 2,800 respondents and 25 personality self-report items from the International Personality Item Pool, collected as part of the Synthetic Aperture Personality Assessment project \citep{Goldberg1999,Revelle2010}. The items use a six-point response scale. We focused on the five neuroticism items (N1--N5), which form a substantively familiar scale and do not require reverse scoring in the provided key.

\begin{figure}[!htbp]
\caption{Empirical Illustration Using the BFI Neuroticism Items}
\label{fig:bfi}
{\centering
\begin{tikzpicture}[font=\figfont]
\begin{scope}[x=320cm, y=0.62cm]
\foreach \y/\lab in {6/Listwise deletion, 5/Pairwise covariance, 4/Item-mean imputation,
    3/Person-mean imputation, 2/{Multiple imputation (PMM)}, 0.5/Manski lower and upper bounds} {
  \node[anchor=east] at (-0.0012,\y) {\lab};
  \draw[black!25, line width=0.3pt] (0,\y) -- (0.031,\y);
}
\draw[densely dashed] (0.010,-0.35) -- (0.010,6.75);
\foreach \x/\y in {0.0233/6, 0.0240/5, 0.0218/4, 0.0264/3, 0.0239/2} \fill (\x,\y) circle[radius=2.2pt];
\draw[line width=1.6pt] (0.0053,0.5) -- (0.0276,0.5);
\draw[line width=0.8pt] (0.0053,0.3) -- (0.0053,0.7) (0.0276,0.3) -- (0.0276,0.7);
\node[anchor=south] at (0.0053,0.72) {.795};
\node[anchor=south] at (0.0276,0.72) {.818};
\draw (0,-0.35) -- (0.031,-0.35);
\foreach \t/\lab in {0/.79, 0.01/.80, 0.02/.81, 0.03/.82} {
  \draw (\t,-0.35) -- (\t,-0.52);
  \node[anchor=north] at (\t,-0.56) {\lab};
}
\node[anchor=north] at (0.0155,-1.3) {Cronbach's alpha};
\end{scope}
\end{tikzpicture}\par}
\figurenote{Dots are the conventional point estimates, the horizontal bar spans the lower and upper bounds, and the dashed line marks .80. Conventional missing-data treatments yield alpha estimates above .80, but the assumption-free lower bound is .795, narrowly below the .80 threshold. Thus, the .80 reliability claim is consistent with standard methods but is not supported by the observed incomplete data alone.}
\end{figure}
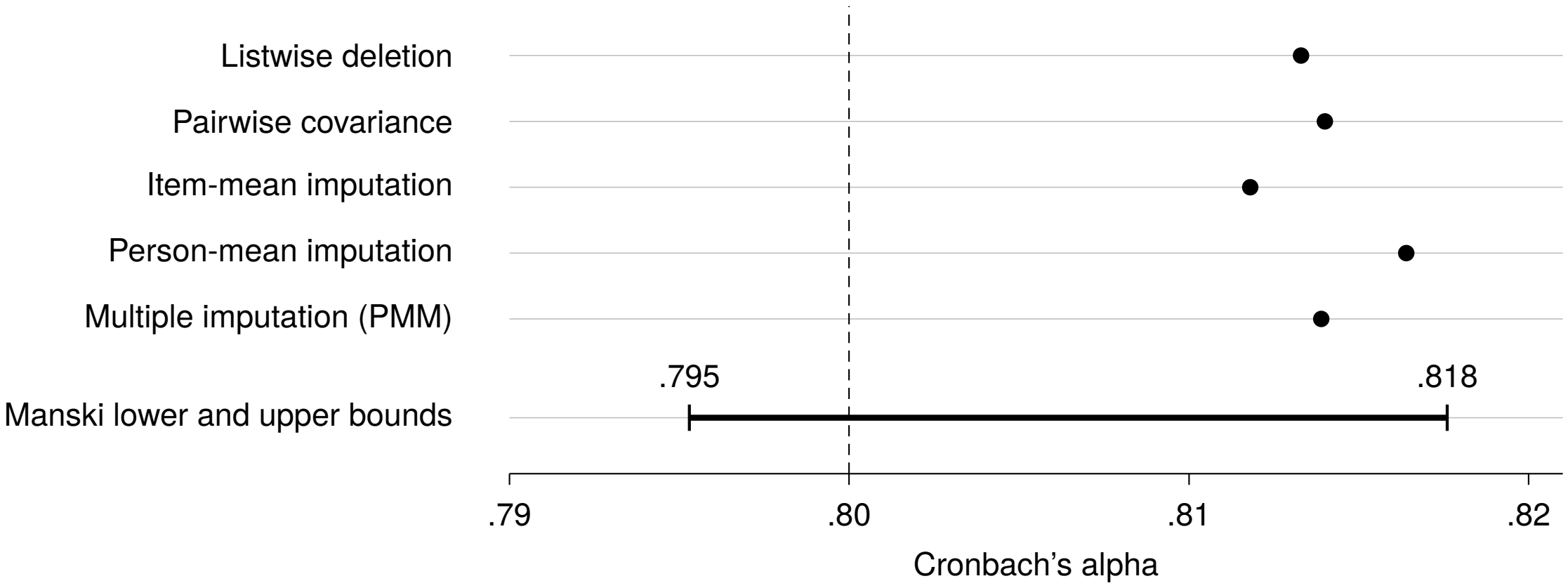

The neuroticism subscale contained 119 missing item entries across the \(2{,}800\times 5\) item matrix, and 106 respondents had at least one missing neuroticism item. We compared listwise deletion, pairwise covariance estimation, item-mean imputation, person-mean imputation, predictive mean matching multiple imputation with 20 imputations, and the proposed Manski bound. The bound was computed using the continuous box relaxation over the observed score range. Because exact enumeration would require \(6^{119}\) completions, it is computationally impossible in this example. Multiple random starts were used for the quadratic optimization, and random integer completions were used as diagnostics. Table~\ref{tab:bfi} and Figure~\ref{fig:bfi} give the results.

\begin{table}[!htbp]
\caption{Alpha Estimates and Bounds for the BFI Neuroticism Items}
\label{tab:bfi}
\centering
\begin{threeparttable}
\begin{tabular}{@{}lcl@{}}
\toprule
Method & Alpha & Detail\\
\midrule
Listwise deletion & .813 & 2,694 complete cases\\
Pairwise covariance & .814 & Pairwise complete covariance matrix\\
Item-mean imputation & .812 & Missing entries replaced by item means\\
Person-mean imputation & .816 & Missing entries replaced by respondent means\\
Multiple imputation (PMM) & .814 & 20 imputations\\
\addlinespace
Manski lower bound & .795 & Continuous box optimization\\
Manski upper bound & .818 & Continuous box optimization\\
\bottomrule
\end{tabular}
\vspace{3pt}
\begin{tablenotes}[flushleft]\small
\item \textit{Note.} PMM = predictive mean matching. The standard deviation of alpha across the 20 imputations was .0006. Among the random integer completions used as diagnostics, the smallest alpha was .805 and the largest was .812.
\end{tablenotes}
\end{threeparttable}
\end{table}

The conventional methods gave very similar estimates, ranging from .812 to .816, and a standard report would therefore conclude that alpha exceeds .80. The bounds qualify that conclusion. The estimated lower bound was .795, only slightly below .80, whereas the estimated upper bound was .818. Thus, the observed incomplete data nearly support a .80 claim without choosing a missing-data mechanism, but the lower endpoint remains below the threshold. The statement ``alpha exceeds .80'' depends on how the missing responses are handled, which the conventional estimates by themselves do not reveal.

\section{Discussion}

In this article, we proposed bounds for Cronbach's alpha that use only the observed item responses and the score range of each item, and we examined them in a simulation study and in a public data set. Existing methods for missing item data generally seek a single estimate of alpha under a missing-data model. The proposed method asks what can be concluded before such a model is imposed. This distinction is important because missing-data assumptions are often difficult to verify and easy to leave implicit. A Manski-type lower bound makes the uncertainty caused by missing responses explicit. The target of the method is a different estimand from that of imputation and likelihood methods, namely the identified set for alpha under score-range restrictions alone.

The simulation showed that whether the lower bound exceeds .80 depends on how far the reliability of the scale lies above .80. When the reliability target was .80, the criterion was never met, because the alpha of the scored responses was already below .80 in most data sets before any response was missing. At .85, it required very low missingness. At .90, it was met in most conditions until missingness reached the upper end of the design. At .95, all tested conditions met the criterion. This result is to be expected, because when many responses are missing, the observed data leave many covariance structures possible, and no method can remove that uncertainty without adding assumptions. The empirical illustration shows the same thing in real data: conventional methods can agree that alpha is slightly above .80 while the assumption-free bound remains slightly below .80.

The method is meant to be used together with model-based missing-data procedures. EM, ML, multiple imputation, and Bayesian models can provide efficient estimates when their assumptions are substantively justified. The bound gives a baseline against which those estimates can be read. If the model-based estimate and the lower bound both exceed .80, the reliability claim is stronger. If the model-based estimate exceeds .80 but the lower bound does not, the claim is conditional on the missing-data assumptions. Readers should be told that it is, especially when item nonresponse may be related to item content.

\subsection{Implications for Psychological Measurement}

In many psychological articles, alpha is reported as a single descriptive number, and missing-data handling is treated as a preprocessing detail. The bound adds a check on whether the reliability claim is identified by the observed item responses. The check is worth making because the reliability of a scale is used to support later claims about individual differences, group comparisons, clinical cutoffs, treatment effects, and associations among constructs. An alpha that exceeds a threshold only after a particular imputation rule has been chosen is weaker evidence than an alpha that exceeds it for every admissible completion of the missing item responses.

In scale development, the lower bound can serve as a sensitivity check. Early-stage scales often have small samples, short item pools, and uneven missingness across candidate items. A conventional alpha estimate may suggest that the item set is adequate, but a low lower bound would show that this conclusion depends on the missing-data assumptions. That information is useful for item revision. It can indicate when the immediate priority should be improving item response rates rather than adding more complex reliability modeling. Conversely, if a developing scale has a high lower bound despite some missingness, the evidence for internal consistency is stronger because it is not tied to a particular imputation model.

In clinical and health psychology, the framework is relevant because missingness is often substantively meaningful. Participants may skip items about suicidality, substance use, trauma, impairment, or stigmatized behavior. Whether participants skip an item may depend on the answer they would have given. The lower bound allows for this possibility without specifying a missingness mechanism. For screening scales, this can be important because reliability evidence may influence whether a score is used for referral, risk stratification, or monitoring change.

In developmental, educational, and longitudinal research, the method can be used to evaluate the reliability consequences of attrition and intermittent nonresponse. These studies often involve planned missingness, age-varying item sets, or participant burden constraints. Planned missingness can be statistically efficient when the design is known and the analysis model is appropriate \citep{GrahamPlanned2006}, but it is still informative to know how much of the reliability evidence comes from the observed responses. The proposed bound can help distinguish two situations that are otherwise easy to confuse: a design with missingness that leaves the reliability claim largely unchanged, and a design where reliability evidence depends on unverifiable assumptions about the unobserved responses. Researchers could simulate anticipated missingness patterns before data collection and ask whether their planned scale would still support an assumption-free .80 conclusion.

The bound is also relevant to transparent reporting. Sensitivity analysis is increasingly expected in psychological research, but reliability is often omitted from such sensitivity checks. Researchers may examine sensitivity of regression coefficients or treatment effects while treating reliability estimates as fixed inputs. With the bound, the reliability estimate can be included in the sensitivity analysis, and the report can separate what follows from the observed item responses from what is added by assumptions. In the language of partial identification, the point estimate from a preferred missing-data model can be presented as an assumption-based refinement of a wider identified set. Readers then do not have to accept a single missing-data model in order to evaluate the reliability claim.

\subsection{Recommended Reporting}

Researchers should report alpha for the sample and missing-data method used in the primary analysis. If the claim extends to the full sample, they should also report the bounds for that sample. A minimal report should include the number of respondents, the number of items, the item score range, the number and percentage of missing item responses, the number of respondents with at least one missing response, and the missing-data method used for any conventional point estimate. These quantities are needed because the width of the bound depends on where the missing responses occur in the person-by-item matrix as well as on how many there are.

The bound itself should be reported with its computational details. Researchers should state whether the bound is exact over the discrete response set or based on the continuous box relaxation; whether item-specific score ranges were used; the optimization tolerance; the number of random starts or diagnostic random completions; and whether a witness completion was found near the lower or upper endpoint. This information parallels broader recommendations that missing-data analyses report both the amount of missingness and the assumptions used to handle it \citep{SchaferGraham2002,Newman2014}. If the continuous lower bound exceeds .80, the report can state that all admissible completions of the observed incomplete matrix yield alpha above .80. If a conventional estimate exceeds .80 but the lower bound does not, the report should state that the .80 conclusion is conditional on the missing-data assumptions used by the conventional method.

As an example, a report for the BFI neuroticism items analyzed above could read as follows: ``The five neuroticism items had 119 missing responses out of 14,000 (0.85\%), and 106 of the 2,800 respondents had at least one missing response. With listwise deletion, Cronbach's alpha was .813 for the 2,694 complete cases. As a sensitivity analysis, we computed score-range bounds for alpha, allowing each missing response to take any value on the six-point response scale (continuous relaxation, multistart optimization). For all 2,800 respondents, the estimated bounds were .795 and .818. The complete-case estimate exceeds .80, but the observed responses alone do not establish that full-sample alpha is at least .80.''

A lower bound below .80 does not say that the population reliability is below .80, nor does it invalidate a scale that has strong theoretical or empirical support. It says that the incomplete item matrix, by itself, permits at least one admissible completion whose alpha falls below the chosen threshold. We therefore describe the method as a sensitivity analysis for reliability claims.

\subsection{Limitations}

The method has several limitations. First, the bound addresses identification uncertainty due to missing item responses, not sampling uncertainty. The interval \([\alpha_{\min},\alpha_{\max}]\) is not a confidence interval and should not be interpreted as one. In a finite sample, the observed responses themselves are random, and a full uncertainty statement would need to combine sampling variability with partial identification. For example, a row bootstrap could be used to recompute the lower and upper endpoints across resampled respondent matrices, or more formal partial-identification confidence procedures could be adapted to cover the endpoint or the identified set \citep{ImbensManski2004,Chernozhukov2007,Stoye2009}. A simple analytic alternative follows from the confidence interval for alpha proposed by \citet{Bonett2002}, which is based on \(\ln(1-\widehat\alpha)\) and has a standard error that depends only on \(N\) and \(K\). Because both limits of that interval increase with the estimate, applying the lower limit to \(\alpha_{\min}\) and the upper limit to \(\alpha_{\max}\) gives an interval that contains the interval one would have computed from the complete data, whatever the missing responses were. For the BFI neuroticism items, this 95\% interval is [.783, .828]. We have not evaluated its coverage in the present simulation. The present article focuses on the identification component because this component is usually not reported when alpha is computed after a single missing-data treatment.

Second, the method inherits the conceptual limitations of Cronbach's alpha. A high lower bound shows that alpha is high for all admissible completions; it does not prove unidimensionality, tau-equivalence, or substantive validity of the scale. The proposed method therefore strengthens the missing-data interpretation of alpha but does not make alpha a universal reliability coefficient. Researchers should still examine dimensionality, item content, response processes, and model-based reliability when those questions are central. In settings where omega, composite reliability, or factor-score reliability is the target coefficient, the present alpha bound should be viewed as an illustration of the broader partial-identification strategy rather than as the final psychometric analysis.

Third, the current implementation is computationally conservative but not a complete solution to global nonconvex optimization. Exact enumeration is possible only for very small numbers of missing entries. For realistic item matrices, the box-constrained optimization problem is nonconvex, whether it is solved directly or through the QP-bisection feasibility formulation. The implementation therefore uses multiple starts and diagnostic checks rather than a proof of global optimality. The simulation and empirical illustration used a continuous box relaxation, which provides a conservative rule but may be slightly wider than the exact discrete bound for ordinal items. Thus, a lower bound below .80 should be read carefully: it means that the continuous relaxation does not establish the .80 threshold, not necessarily that the exact discrete lower bound must also be below .80.

Fourth, the simulation design was necessarily selective. It used a single-factor model with equal loadings, balanced ordinal categories, a focused reliability range around the .80 decision threshold, relatively low missingness levels, and a limited set of missingness mechanisms. It did not include response formats with fewer than five categories, for which the alpha of the scored responses departs further from that of the underlying continuous responses. It also evaluated only the lower bound: the conventional missing-data treatments used in the empirical illustration were not applied to the simulated data, so the simulation does not show how far those estimates fall from the complete-data alpha under each mechanism. The 10 replications per condition were adequate for locating the threshold boundary, but the design is far from a complete survey of psychometric settings. Real psychological instruments may have unequal loadings, multidimensional structure, local dependence, skewed response distributions, careless responding, response-style effects, or mixed missingness mechanisms. The empirical illustration helps show that the method is usable in real data, but one applied example cannot establish performance across the diversity of psychological measurement settings.

Finally, the current bound uses only score-range restrictions. We chose this restriction because it gives a baseline that does not choose among MCAR, MAR, or MNAR. However, in some applications this baseline may be overly conservative because researchers know more than the item ranges. Planned-missingness designs, skip rules, item exposure probabilities, longitudinal ordering, or substantive constraints on response patterns may rule out some completions. The present framework does not yet incorporate these additional restrictions. It also does not test whether the missingness mechanism is MCAR, MAR, or MNAR. Its purpose is to state what follows without choosing among those mechanisms.

\subsection{Future Directions}

We see five directions for future research. The first is computational. Stronger optimization methods are needed for large item matrices with many missing entries. Convex relaxations, branch-and-bound methods, mixed-integer quadratic programming, and problem-specific screening rules could provide tighter bounds and clearer convergence guarantees. A software implementation should report feasibility and infeasibility diagnostics along with the numerical bound whenever possible.

The second direction is statistical inference. The present bounds condition on the observed incomplete sample. It would be useful to combine partial identification with sampling uncertainty, for example through row-bootstrap confidence regions for the identified set, one-sided confidence bounds for \(\alpha_{\min}(P)\), or Bayesian partial-identification procedures. Such methods would distinguish three quantities that are often conflated: the point estimate under a model, the sampling variability of that estimate, and the nonidentification caused by missing responses. For the .80 reporting rule, a population-level statement would require that a lower confidence bound for the population lower endpoint exceed .80; a sample lower bound above .80 is not sufficient.

The third direction is psychometric generalization. The same logic can be extended beyond Cronbach's alpha. Bounds could be developed for omega, coefficient H, SEM-based reliability, split-half reliability, test--retest reliability, multilevel reliability, longitudinal reliability, validity correlations, and reliability of factor-score estimates \citep{Raykov1997,GreenYang2009,Flora2020,Viladrich2017}. For ordered-category items, a bound for alpha based on polychoric correlations is a natural candidate. It does not follow from the present derivation, because that coefficient depends on estimated thresholds and latent correlations and is not a quadratic function of the item scores. Each extension requires its own derivation because the target coefficient may depend on a latent-variable model rather than directly on the observed covariance matrix. The question in each case is the one studied here, namely which reliability claims are supported by the incomplete data alone.

The fourth direction is the incorporation of transparent substantive restrictions. The fully assumption-free bound is useful as a baseline, but it may be wider than necessary. In planned missingness designs, the design itself may impose known constraints. In clinical questionnaires, skip logic may restrict possible missing responses. In longitudinal studies, monotonicity or temporal ordering assumptions may restrict the possible response sequences. With such restrictions, each added assumption would narrow the identified set, and researchers could report a sequence of results that runs from the score-range bounds through design-informed and substantively constrained bounds to model-based point estimates.

The fifth direction is design planning. Because the lower bound is sensitive to scale length, response categories, true reliability, and missingness proportion, the method can be used prospectively. Researchers planning a study could simulate anticipated missingness patterns and evaluate whether the planned instrument is likely to support an assumption-free .80 conclusion. Used in this way, the bound would indicate how much missingness a scale can tolerate before reliability claims become assumption-dependent.

\section{Conclusion}

Missing item responses make Cronbach's alpha only partially identified unless the analyst imposes assumptions about the missing-data process. Standard methods resolve this problem by choosing assumptions and producing a point estimate. The proposed method instead computes the range of alpha values compatible with the observed responses and known item score ranges. The lower bound supports an assumption-free .80 reliability conclusion when it exceeds .80 and indicates when that conclusion depends on additional assumptions. In the simulation, the lower bound exceeded .80 only when the reliability of the scale was well above .80 and few responses were missing, and in the empirical illustration the conventional estimates were above .80 while the lower bound was below it. Because alpha remains widely used in psychological research, we recommend reporting the bound next to the conventional estimate, so that readers can see whether a threshold conclusion depends on how the missing responses were handled.
\printbibliography
\end{document}